ORIGINAL PAPER

# A four-condition account for consent’s role in personal information flows

**Ignacio Cofone**[1]

**Abstract**

Many privacy and data protection law regimes treat individual consent as a universal transmission principle, meaning that the main way to provide a legal basis to a data practice is to have a data subject agree to it. This paper develops a test for identifying when consent is the right governing principle, drawing on contextual integrity’s recognition that transmission principles are plural and context-sensitive. Individual expressions of agreement, this paper argues, should govern an information flow only when four conditions obtain. The information flow must be subject-centered, so that its moral permissibility turns primarily on the data subject’s claims; no role-based duty or institutional obligation that holds independently of the subject’s agreement may already apply to the information flow; its consequences must impose limited burdens on third parties and collective goods; and a reasonable person must be able to foresee the main downstream implications and risks. Distinguishing experiential, authorizational, and structural dimensions of autonomy shows that, even on autonomy-based grounds, nominal agreement in parts of the data economy does not perform the legitimating function consent is presumed to serve. The paper proposes criteria for selecting the transmission principle suited to each informational context.

## Introduction

Privacy and data protection laws across jurisdictions generally rely on individual consent as the central mechanism for legitimizing information transfers, namely the collection or sharing of personal information. Whether consent is cast as ‘notice and choice’ in the United States, as ‘informed consent’ in bioethics-inflected regimes, or as one of six legal bases under the European Union’s General Data Protection Regulation (GDPR), an information flow has a sufficient legal basis if its data subject agrees (Solove, 2013, 1882–1885). This reflects a commitment to individual control over personal information inherited from the role of autonomy in contract law, liberal political theory, and consumer protection.

The ethical problem is that this commitment is poorly calibrated. Consent does normative work in some informational contexts, such as deciding whether to allow the recording of an intimate encounter or authorizing disclosure of medical records to a specialist. But in many others (e.g., accepting a platform’s terms of service, downstream use of behavioral data by unknown parties, inferential profiling across companies and platforms), consent does not perform that function. Treating consent as decisive across contexts is normatively problematic because it creates the appearance of legitimacy when the conditions that would give individual consent that legitimating role are absent (Barocas & Nissenbaum, 2014, 55–66). The reliance on consent across contexts reflects a failure to ask which principle fits the context best.

Individual consent should be decisive in determining the legitimacy of an information flow, this paper argues, only when the subject’s authorization can confer that legitimacy, which requires four conditions. The proposed test asks whether permissibility turns on the subject, whether role-based duties already apply, whether externalities on third

✉ Ignacio Cofone
ignacio.cofone@law.ox.ac.uk

[1] Institute for Ethics in AI and Faculty of Law, University of Oxford, Oxford, UK

parties are limited, and whether downstream uses are foreseeable. When these conditions are jointly satisfied, consent is the governing principle, and a genuine agreement (one free of coercion and deception, given with realistic alternatives; see O’Neill, 2003, 4) determines legitimacy. But when one or more are not met, other principles should govern the information flow, either alongside consent or in its place.

The mistake common to most jurisdictions is failing to ask which principle should govern a given information flow. Transmission principles (i.e., the normative basis on which an information flow is legitimate) provide a framework for this inquiry. Contextual integrity established that transmission principles are plural and context-sensitive, and that consent is one among several (Nissenbaum, 2004, 131–138; Nissenbaum, 2010, 127–157). Consent, confidentiality, reciprocity, and necessity are distinct principles suited to different informational contexts.

Critiques of consent in privacy and data protection law have established for over a decade that consent, as currently implemented, is ineffective at achieving its objectives (Barocas & Nissenbaum, 2014; Solove, 2013). Proposals to fix this issue through improved design address only part of the problem. Recent work, for example, proposes ‘demonstrably informed consent’ requiring organizations to prove users understood material terms and ‘prosocial friction-in-design’ that replaces one-click acceptance with structured comprehension checks (Frischmann & Vardi, 2025, 40, 48–50). Both proposals address deficiencies in current practices of how consent is obtained, so they presuppose that consent is the right transmission principle whose implementation needs fixing. But individual consent might be the wrong normative tool altogether in many contexts even under idealized conditions. The question this paper takes up is therefore how one can determine whether consent is the right governing principle for a given class of information flows, and which principle should govern when it is not. For regimes that already limit consent, as the GDPR partly does, the answer explains when those limits are justified.

The argument in this paper is about individual consent, not about individual control over personal information more broadly. Privacy-as-control covers mechanisms beyond consent, including rights of access, correction, deletion, and portability, and a scoping of the limits of consent does not necessarily extend to all of them (Birnhack, 2026). The ‘control over personal information’ idea conflates three distinct critiques: of notice-and-choice mechanisms, of privacy self-management, and of control as a value (Zeitouni, 2026, 46–48). The issue here is whether individual consent (a discrete act of authorization at a specific moment) should be decisive across contexts.

## Consent in privacy and data protection

### Consent as a dominant principle

Consent is central to data protection worldwide. In the EU and the UK, where consent carries less weight than elsewhere, it is one of six legal bases under Article 6 of the GDPR (in the UK, one of seven under the UK GDPR, which since 2026 includes ‘recognised legitimate interests’; Data (Use and Access) Act 2025, s 70). Outside Europe, its dominance is greater. Most South American data protection statutes, such as Argentina (Ley 25.326, art 5), Uruguay (Ley 18.331, art 9), Colombia (Ley 1581 de 2012, art 9), and Peru (Ley 29733, art 5), rely on consent as the primary legal basis (with the exception of Brazil’s Lei Geral de Proteção de Dados Pessoais (art 7) and Ecuador’s Ley Orgánica de Protección de Datos Personales (art 7), which follow the GDPR in providing several legal bases). In Asia, Singapore’s Personal Data Protection Act (s 13), South Korea’s Personal Information Protection Act (arts 15(1), 23(1)), and Japan’s Act on the Protection of Personal Information (arts 18(1), 20(2), 27(1)) each place consent at the center of their frameworks. In North America, the United States’ sectoral approach operates primarily through notice-and-choice (Solove & Hartzog, 2014, 592, 634), and Canada’s Personal Information Protection and Electronic Documents Act (PIPEDA) relies primarily on consent (sch 1, cl 4.3). Across the world, several regimes treat consent as the default basis for collection, processing, and sharing, subject only to enumerated exceptions, giving it a larger role than the GDPR does.

The GDPR’s six bases (consent, contractual necessity, legal obligation, vital interests, public interest, and legitimate interests) form a more pluralistic framework than those of the regimes centered on consent. Yet even there, consent suffices to supply a lawful basis for processing personal information, as each of the six bases does. Consent also retains practical prominence, because controllers rely on it frequently, even though mandatory principles (fairness, purpose limitation, data minimization under Article 5) constrain all processing regardless of which legal basis applies. EU law also makes consent decisive for some practices. For example, the ePrivacy Directive requires the user’s consent before tracking cookies and similar technologies store or read information on her device (Article 5(3)), and the Digital Markets Act prohibits gatekeepers from combining personal data across their services unless the user consents (Article 5(2)). The issue the paper addresses therefore arises most intensely in the regimes centered on consent, but it exists in EU law too.

Giving consent that primacy reflects a view that the right way to govern information flows is to let individuals decide whether to permit or prohibit specific uses of their data. The view has understandable appeal. It accords with liberal commitments to self-determination, it appears to respect pluralism about the value of privacy, and it provides some protection while avoiding paternalism. Yet it depends on contestable assumptions, such as that the individual data subject is the right party to decide whether each information flow is legitimate, that agreement carries autonomy value across all institutional and technological contexts, and that a single legitimizing mechanism is appropriate across practices as varied as medical disclosure, behavioral advertising, and public health surveillance.

The gap between these assumptions and how consent operates in practice is well documented. Privacy policies are so long and so numerous that reading every policy one encounters would take hundreds of hours a year, and their complexity and opacity make those one does read hard to understand (McDonald & Cranor, 2008, 543). Behavioral research shows systematic biases in evaluating data risks, including hyperbolic discounting, status quo bias, and underestimation of cumulative harms (Acquisti & Grossklags, 2005, 26). The asymmetry between users and data controllers in knowledge, bargaining power, and capacity to choose and monitor downstream uses has increased as information transfers among companies have become more complex (Waldman, 2018, ch. 4–5).

AI makes the problem worse by extending information flows along what Helen Nissenbaum calls a ‘data food chain’ (collection, aggregation, inference, application) that extends far beyond the point of consent (Nissenbaum, 2019, 235–238). When data moves ‘up’ from individual collection to aggregate inference and ‘down’ from algorithmic outputs to individual consequences, the contextual norms that covered the original information transfer may no longer apply, so consent obtained at one stage does not legitimize practices at another.

Each of these is an implementation problem. Even if all of them could be removed, the question of when consent is the right principle would remain.

## The plurality of transmission principles

The argument relies on the idea that the evaluation of information flows is context-relative because the ethical principles governing information are plural.

First, the legitimacy of information flows is determined by the norms of specific social contexts (Nissenbaum, 2010, 127–147). Confidentiality and professional duty govern information flows in a medical context, fair dealing and proportional disclosure in a commercial transaction, and necessity and collective welfare in a public health emergency. Privacy is violated when information flows breach contextual norms. This reframing shifts the evaluative question from ‘did the individual consent?’ to ‘is this information flow consistent with the norms of its context?’

Second, legitimacy is context dependent. Contextual norms for information flows depend on three kinds of parameters: the type of information, the identities and roles of parties (sender, subject, recipient), and the transmission principles under which the information moves (Nissenbaum, 2018, 839; Nissenbaum, 2019, 228–230). Different contexts generate different configurations of these parameters. What counts as legitimate disclosure of health information to a physician is not what counts as legitimate disclosure of the same information to an employer or advertising network.

Third, transmission principles are plural. Consent is one. Confidentiality, reciprocity, necessity, role-constrained disclosure, and institutional accountability may all govern information flows in different contexts (see Nissenbaum, 2010, 140–145). When a physician shares a patient’s information with a specialist, the governing principle is confidentiality, which binds the specialist as well, and the patient’s consent operates within those limits (Sect. "No Independent Role-Duty Override"). When a data breach exposes personal records, the violation is of confidentiality, the custodian’s obligation to safeguard information entrusted to it.

Which transmission principle should govern is a question prior to whether consent was obtained. A transmission principle governs an information flow when it supplies the standard that settles whether that information flow is legitimate. A governing transmission principle can still operate within side-constraints, such as the fairness and data minimization requirements of data protection law. When a practice involves several information flows (collection followed by downstream uses, for example), different principles can govern different information flows within it, producing layered regimes such as those discussed in Sect. "The Test Applied". An information transfer (a collection, a disclosure, or a sale) is the kind of information flow in which information moves from one party to another. Downstream uses such as aggregation, profiling, and inference are also information flows, but they need not involve a transfer. Treating principle selection as the prior question grounds criteria for identifying when consent should be decisive. The test developed below therefore asks whether consent is the right principle for a given class of information flows, and when it is not, which principle should govern instead.

‘Transmission principle’ is a functional category. The principles differ in kind. Consent is an individual normative power, confidentiality is a relational obligation, and institutional accountability is a systemic property of governance structures. What unifies them is their functional role, since each specifies the normative basis on which an information flow is legitimate. The category is defined by what transmission principles *do* (settle whether an information flow is legitimate) rather than what they *are* (norms, powers, institutional properties).

Contextual integrity identifies when information flows violate contextual norms but has been criticized for lacking an independent normative element capable of evaluating and reforming those norms (Birnhack, 2026). For consent, the test supplies that element. Its conditions turn on whose claims are at stake, what duties apply, who bears the consequences, and what the subject can foresee, none of which depends on what practice currently accepts, so they apply even when settled norms are absent or unjust.

## When should consent be decisive?

Consent is decisive for an information flow when it is the governing transmission principle, so that a genuine agreement makes the information flow legitimate and a refusal makes it illegitimate. Four conditions must obtain for consent to be decisive (i.e., be the governing principle). When they do not, other principles must govern the information flow, either in place of consent or alongside it. All four are necessary, but for different reasons. Conditions 1–3 are normative premises that specify when an information flow’s legitimacy is the kind of thing individual authorization can determine. Condition 1 concerns what grounds the permissibility of the information flow itself. Condition 2 reflects that a duty-holder’s obligations can limit what the subject may authorize. Condition 3 concerns downstream consequences, which can burden others even when the subject’s claims alone settle whether the initial information transfer is permissible. Condition 4 is an enabling condition that determines whether consent can function in the given institutional environment, and so when authorization carries autonomy value.

### Subject-centered permissibility

The first condition requires that the information flow primarily affects the person whose permission is asked for, so permissibility depends on the subject’s standing to permit or refuse (i.e., it turns primarily on whether a data subject authorizes the disclosure, recording, or use). ‘Primarily’ means that the claims and interests that settle whether the information flow is permissible are mainly the subject’s, and not those of other parties, institutions, or the public.

The condition follows from the scope of someone’s consent’s normative power. Consent operates by one party authorizing another to act in ways otherwise impermissible (Hart, 1955, 184; Hurd, 1996). So it can perform this function only when the consenting party holds the claims that the act would otherwise infringe (Owens, 2012, ch. 7; Dougherty, 2021). When permissibility turns on institutional obligations or public interests rather than the subject’s standing, that individual’s authorization cannot by itself determine legitimacy because the consenting subject would be authorizing something that is not hers to authorize.

Consider the recording of intimate encounters as an example that does satisfy this condition. Permissibility depends on whether those involved authorized it (Slane & Langlois, 2018, 63–79). No institutional obligation, public interest, or role-based duty applies. A data breach at a health insurer, by contrast, is impermissible regardless of whether subscribers consented to the insurer’s collection of their data. The wrong lies in the custodian’s failure to maintain data security. Library circulation systems, similarly, require borrowers to identify themselves because a library’s institutional function (a collective good) depends on tracking loans, so the information flow’s permissibility turns on that function and not on the borrower’s authorization.

### No independent role-duty override

The second condition requires that the information flow is not already subject to duties that hold independently of the subject’s agreement, arising, for example, from professional obligation, confidentiality, or public-law constraints. Consent cannot lower the protections such duties require.

In professional and public-law relationships, the duty-holder’s obligations are owed to the beneficiary and often to the institution or public the role serves. The beneficiary’s agreement alone cannot satisfy them (Frankel, 2011, 44–48; Miller, 2011; Fox-Decent, 2011, ch. 4). Fiduciary law does let a fully informed beneficiary waive some duties owed to her, but the dependence and information asymmetry that ground the duty limit such waivers (Restatement (Third) of Agency § 8.06(1); Uniform Trust Code § 1009), and a beneficiary lacks standing to waive obligations owed to the public. Without this condition, consent could waive protections that exist precisely because the relationship is characterized by dependence, information asymmetry, or public trust.

A physician–patient relationship, for example, carries duties of confidentiality and care that exist independently of patient consent. A patient’s agreement does not by itself make it legitimate for the physician to sell her medical records to a data broker. The physician’s professional duties limit legitimate uses regardless. Consent still has a role, since a patient can authorize disclosure, for example, to a specialist. But consent operates within boundaries set by those duties. Federal health privacy law in the United States nonetheless allows such a sale with the patient’s written authorization (45 C.F.R. § 164.508(a)(4)), and condition 2 would argue against that rule.

It has been argued that what this condition captures understates consent’s role because consent functions not merely as a condition on pre-existing permissions but as a normative power generating new permissions (Mills, 2022). On this view, consent in medical contexts creates authorization for disclosures that would otherwise be impermissible. The distinction between consent as a power and as a condition, however, does not undermine the argument, which already treats consent as a normative power (Sect. "Subject-Centered Permissibility"). A normative power operates only over claims that its holder has, and the duties defining the professional relationship are owed partly to parties other than the patient (see Z v Finland, 1997, paras. 95–97), so a patient’s power to create new permissions does not cover them.

## Limited third-party externalities

The third condition requires that the information flow’s consequences, including those of refusal, do not significantly burden third parties. When externalities are substantial, consent cannot legitimize the information flow because its effects extend to parties who have not authorized it.

The normative basis for this condition is agent relativity, since authorization binds only the authorizing agent. One person’s consent cannot legitimize consequences borne by others for the same reason one person cannot waive another’s right (Hart, 1955, 180, 184). When effects are borne by third parties or collective goods, the relevant normative question is whether the burden is justified. That question requires transmission principles (necessity constrained by proportionality, institutional accountability) whose legitimacy derives from the interests of affected parties, not from that individual’s agreement. Externalities from refusals to share information are a little different than those from sharing information because withholding a benefit from others does not necessarily infringe their rights. They count when others have a claim to the subject’s contribution, as when epidemic control depends on broad participation and each beneficiary owes a fair share (Hart, 1955, 185; Rawls, 1964; Giubilini et al., 2018). The subject’s refusal is then not hers alone to decide, just as her authorization would not be.

In public health surveillance, contact tracing during outbreaks generates positive externalities benefiting individuals not party to any consent transaction. Because refusal would undermine public goods, the governing principle is necessity constrained by proportionality (Cofone, 2021, 193–199, 229–235). Public health law already applies necessity and proportionality to these information flows (GDPR, arts 6(3), 9(2)(i); European Data Protection Board, 2020a, paras. 4, 26; Siracusa Principles, paras. 10–11, 25; see also Childress et al., 2002, 173). The condition explains that practice but it would apply even if the practice were otherwise. It is also an argument against current practice in most jurisdictions for direct-to-consumer genetic testing, where the law relies mainly on the customer’s consent although the externalities are substantial (Sect. "Seven Illustrative Cases").

Consent cannot be decisive when substantial consequences of the information flow extend beyond the consenting subject. When externalities are limited, consent can be the governing principle, but when they are substantial (public health data, genetic information revealing facts about relatives, platform practices whose aggregate effects shape social and political outcomes), one person’s consent is insufficient.

## Adequate foreseeability

The fourth condition requires that a reasonable person can understand the principal downstream consequences and risks well enough for authorization to carry autonomy value. The condition follows from the epistemic requirements of valid consent because authorization is an intentional act directed at a specified state of affairs and carries normative force only to the extent that the agent can form an adequate representation of what she is authorizing (Manson & O’Neill, 2007, 72–80; Beauchamp & Childress, 2019, ch. 4). Authorization of consequences one cannot reasonably foresee does not constitute valid consent because the intentional structure required for it is absent. This assumes that consent authorizes consequences as well as acts, an assumption Sect. "Three Dimensions of Autonomy" defends against the view that understanding the act suffices. Because the standard is what a reasonable person can foresee, the condition turns on the information environment, so its failure is a reason in favor of having a principle other than consent govern the information flow.

Foreseeability is satisfied in many interpersonal and bounded institutional interactions. Sharing personal news with a close friend carries a foreseeable risk of further sharing with mutual acquaintances, but the scope is bounded and relatively predictable. The friend could, hypothetically, also post the news online after a falling-out, but that posting would be a separate information transfer that the subject did not authorize, and it would breach the friend’s duty of confidence. Foreseeability concerns what an agreement purports to authorize. By contrast, platform data practices typically involve downstream uses (inferential profiling, cross-context tracking, algorithmic decision-making, among others) that the agreement purports to authorize but that a reasonable person cannot foresee at the point of consent (Barocas & Nissenbaum, 2014, 55–66). The ‘data food chain’ through which information moves from collection to aggregation, inference, and application creates layers opaque to a data subject that improved notice alone cannot make transparent (Nissenbaum, 2019, 237–241). When foreseeability is absent, an authorization lacks a determinate object, so agreement loses autonomy value.

Recent proposals, such as requiring demonstrably informed consent or prosocial friction-in-design (Frischmann & Vardi, 2025, 40, 48–50), would improve consent’s epistemic quality when foreseeability is possible, but they do not make consent capable of legitimizing information flows when foreseeability is absent. When downstream uses of data are determined by algorithmic processes that even the data controller cannot fully predict, neither friction nor comprehension testing can make them foreseeable. In such cases, the correct governing principle is institutional accountability, placing the burden of justification on the data controller. The test separates foreseeability as an agreement quality that can be improved (addressed by friction-in-design and comprehension checks) from foreseeability as a property determining whether consent is the right principle. The proposals address the former, while the test addresses the latter.

## The test overall

The four conditions are jointly necessary and, given genuine agreement, jointly sufficient for consent to be decisive. Together they identify a specific class of information flows: localized, interpersonal, or tightly bounded practices in which the subject’s authorization determines legitimacy. In large-scale, opaque, multi-party data interactions, where foreseeability and limited externalities are generally absent, the conditions are not met, and consent is not decisive even if obtained.

Some conditions, such as limited externalities and adequate foreseeability, admit degrees. Harder cases involve partial satisfaction, as when externalities are modest or foreseeability obtains for primary but not secondary uses. In such cases, the test asks which conditions are only partly satisfied, what governance would address each concern, and whether a layered regime combining consent with supplementary principles is warranted. Section "Seven Illustrative Cases" works through two such cases, employment background checks and direct-to-consumer genetic testing. The test is therefore better understood as grounding a defeasible presumption, because a judgement that a graded condition is met can change when the evidence about the information flow changes. When all four are satisfied, consent is presumptively the right principle. When one or more are not met, the presumption is defeated and the condition failure identifies the alternative.

That consent is the right principle does not mean any agreement will do, since a particular agreement may lack the autonomy value consent provides. Once consent is identified as decisive, a separate question is whether the agreement is genuine. It is not in at least three circumstances relevant to information flows, namely coercion, absence of outside options, and deception.

Coercion vitiates consent regardless of whether the four conditions are met. Suppose an employer demands access to an employee’s personal social media accounts as a condition of continued employment, and suppose the information transfer is subject-centered (condition 1), free from independent role-based duties applying to the specific content (condition 2), limited in externalities (condition 3), and foreseeable in its downstream uses (condition 4). As Sect. "Independence from Social Norms" argues, the practice as usually carried out does not meet conditions 3 and 4, but under these assumptions consent would be the right principle. Even so, the employee’s agreement would not constitute consent, because the employer proposes to make her worse off than her baseline of continued employment unless she complies (Nozick, 1969; see also Wertheimer, 1987), and when refusal would cost her a job she depends on that threat eliminates the voluntariness that gives consent its normative force. EU data protection guidance reaches a similar verdict for employment in general, because the employee’s dependence on the employer makes refusal risky (European Data Protection Board, 2020b, para. 21). Absence of outside options produces the same result through a different mechanism. A user who must accept a platform’s terms to access essential digital infrastructure may face bounded data practices for which consent is otherwise the right principle. But a take-it-or-leave-it choice with no realistic alternative produces acquiescence, which lacks the normative weight that authorization carries (Faden & Beauchamp, 1986, 278).

Deception also defeats consent. Dark patterns (interface designs exploiting cognitive biases to obtain agreement from users) separate what a person agrees to from what they would authorize, producing agreement without consent. One study found dark patterns in 95% of 240 popular mobile apps, another found that only about 12% of the consent pop-ups it collected from 680 of the top 10,000 UK websites met minimal requirements derived from European law, and a third found 1,818 instances of dark patterns across about 11,000 shopping websites (Di Geronimo et al., 2020; Nouwens et al., 2020; Mathur et al., 2019). When agreement is obtained through deception, it does not constitute consent even if consent is the decisive principle (see Dougherty, 2013). The regulatory response to dark patterns is to impose requirements on the quality of agreement, such as design standards, comprehension verification, and enforcement against deceptive choice architectures.

The distinction between consent as the wrong principle and consent as the right principle improperly obtained has practical consequences in terms of regulatory responses. When the test identifies a condition failure, the response is to select a different governing principle. When the four conditions are met but agreement is coerced, given without outside options, or obtained by deception, the response is to reform the conditions under which agreement is obtained. Proposals to improve consent interfaces, mandate friction-in-design, or require demonstrably informed consent (Frischmann & Vardi, 2025, 40, 48–50) address the second. They cannot address the first, and treating the first as if it were the second leads reformers to redesign consent interfaces for information flows that consent should not govern. Foreseeability failures are susceptible to this conflation because improved notice and comprehension checks treat foreseeability as an agreement quality issue, when it is a property of the information environment (Cofone, 2026).

## Autonomy and conservatism

### Three dimensions of autonomy

For many, privacy’s purpose is to protect individual autonomy (the capacity to control what others know about you and so shape your self-presentation, social relationships, and life plans) and consent-based data governance serves this purpose (Rössler, 2005, ch. 3; Westin, 1967, 7; Fried, 1968, 477, 482; Rachels, 1975). The autonomy objection to the test draws on this view, holding that weakening consent’s centrality weakens individuals’ control over information about themselves. Consent may serve three dimensions of autonomy.

Experiential autonomy, the first dimension, is the subjective sense of control, the felt experience of having a say in how information about oneself is used. Consent provisions can serve this dimension even when they give the subject no actual control, by providing the psychological experience of choice. The experience of choosing is indeed part of what makes consent an exercise of agency. But experiential autonomy alone does not justify the role privacy and data protection law assigns to consent. A felt sense of control that does not track actual control is, at best, incomplete autonomy and, at worst, manipulation, in which the appearance of agency substitutes for its substance (Brandimarte et al., 2013, 340). Consent legitimates only through authorization, which requires that the subject endorse consequences she can identify, and a felt sense of control can exist without that.

Authorizational autonomy, the second dimension, is the normative power to permit or refuse specific uses of information about oneself. Consent, properly understood, is designed to serve this dimension (Faden & Beauchamp, 1986, 276–277, 280). When the four conditions are met, authorizational autonomy is engaged. When condition 4 is not met, the conditions for authorization are absent. When any of conditions 1–3 is not met, the subject’s authorization, however genuine, does not cover all the claims at stake. In either case, treating individual agreement as decisive gives it normative weight it lacks.

One version of the autonomy objection contends that consent withstands these critiques because the information requirements for valid consent are context-insensitive, requiring that the agent understand the nature of the act but not every downstream consequence (Mills, 2022). On this view, a user who agrees to data collection understands that her data will be processed, and that suffices.

That is correct when a data flow and its reasonably foreseeable consequences are closely aligned. It does not hold in data economy environments where the act (‘I agree to data collection’) underdetermines consequences (inferential profiling, sale to data brokers, algorithmic decision-making). The gap between act description and consequence description reflects a disagreement about what consent authorizes. If consent is understood as act-relative (i.e., as permission for the act as described, regardless of downstream consequences), act understanding suffices for valid authorization, and foreseeability of consequences is an agreement quality concern akin to coercion or deception. If consent is understood as endorsement of consequences the subject is prepared to accept, act understanding is insufficient when consequences are opaque, and foreseeability becomes a condition for consent to be the right principle.

The choice between accounts determines whether foreseeability’s absence is a reason to select a different governing principle or to improve the consent process. In informational contexts, the privacy interest concerns what happens to information after it moves, and the act of agreement at collection does not settle that. On the conception of privacy adopted here (Sect. "The Plurality of Transmission Principles"), each downstream use is itself an information flow, so consent to the initial information transfer authorizes later information flows only if its object includes them, and it can include them only if the subject can represent them. The question of whether the subject endorses downstream consequences cannot be answered by reference to the act description. Foreseeability belongs in the test itself because the gap between act and consequence persists however well consent to the act is obtained.

Structural autonomy, the third dimension, is the presence of the background conditions that must obtain for autonomous choice to be meaningful. It concerns individual control broadly, but it matters here because without these conditions consent cannot perform the function the law assigns to it. The background conditions include absence of domination, adequate information, availability of alternatives, and institutional arrangements that do not place individuals in positions where nominal choice conceals systemic coercion (Pettit, 1997, ch. 2–3; Raz, 1986, ch. 14–15). In environments that systematically lack the conditions for meaningful choice, consent mechanisms do not secure structural autonomy and can hide its absence. An individual who must accept a platform’s terms of service to access essential digital infrastructure, for example, is not exercising structural autonomy by clicking ‘agree’. She instead operates within a structure that rules out meaningful alternatives.

Structural autonomy draws on an insight underlying relational autonomy, that autonomous agency is constituted by social and institutional conditions, not merely exercised within them (Mackenzie & Stoljar, 2000, 3–31; Friedman, 2003, ch. 2). Relational autonomy theory provides an account of why consent under structural inequality is a qualitatively different kind of act, one that relational theorists often analyze through the formation of adaptive preferences (Christman, 2014; Stoljar, 2014). The test captures this insight through specific conditions (foreseeability, limited externalities, absence of overriding duties) rather than through the broader relational framework, but the two rest on the same normative foundation, since consent carries autonomy value only when the background conditions for meaningful agency obtain.

This three-form distinction shows that the autonomy objection conflates values that support different conclusions. Experiential autonomy favors relying on individual agreements but has little independent legitimating weight. Authorizational autonomy favors doing so only when the conditions for authorization are met. Structural autonomy often favors non-consent governance in the data economy, because the structures making consent meaningful are absent. Control as a mechanism (consent, notice-and-choice) differs from control as an aim (meaningful influence over informational lives), so one can reject consent as the dominant mechanism while endorsing individual control through rights of access, correction, portability, and participatory governance (Zeitouni, 2026, 55–57). There can be more autonomy in a regulatory environment that does not demand constant, pro forma consent than in one that does.

Consent’s domain depends on a distinction between first-order and second-order choice. A first-order choice is a decision about a specific action, and a second-order choice is a decision about the framework within which first-order choices are made (Sunstein, 2013, 5–12). Individuals and institutions can both make second-order choices, including governance decisions, about when consent should operate. Law, as currently structured, demands continual first-order choices, such as each terms-of-service acceptance, cookie banner, and data-sharing permission. The result is decision fatigue, in which individuals must decide matters they cannot evaluate, without the prerequisites of meaningful choice. A second-order approach would use rules that assign a transmission principle to each class of information flows in advance and reserve first-order consent for the cases the test identifies, in which it matters most.

The second-order framework raises the question of who decides, and on what authority. If the answer is unconstrained regulatory discretion, the proposal faces a democratic legitimacy objection, since it replaces individual choice with centralized choices. But the answer is not unconstrained discretion. For each class of information flows, the test asks whether the conditions for consent to carry normative weight are present. When they are, consent governs. When they are not, the failed condition indicates the alternative. Failure of condition 1 points to public interest justification, condition 2 to confidentiality or role-constrained disclosure, condition 3 to necessity constrained by proportionality, and condition 4 to institutional accountability (Sect. "A Typology of Transmission Principles" sets out the mapping). The decision is constrained by the features of the information flow that the four conditions track.

The conservatism objection (Sect. "Independence from Social Norms"), which holds that contextual integrity defers to existing norms, has a counterpart in the worry that moving to structural regulation grants too much authority to the state. The test answers both worries, because each condition invokes a standard independent of existing practice and of regulatory preference. Foreseeability, for example, is a normative standard about what a reasonable person can understand, and its application depends on the opacity of the information environment, which regulatory preference does not change.

If structural autonomy requires conditions that make meaningful choice possible (absence of domination, adequate information, alternatives), then a second-order framework securing those conditions serves structural autonomy more effectively than a regime demanding first-order consent in their absence. Clicking ‘agree’ to a platform’s terms when there is no real alternative is not an exercise of autonomy, and delegating the decision to an unconstrained regulator would not be one either.

## Independence from social norms

The conservatism objection holds that contextual integrity, because it takes existing norms as its starting point, ratifies the status quo and cannot ground critique of norms that are unjust, oppressive, or distorted by power (Zimmer, 2010, 318–320; Martin, 2013). A realist version of the objection specifies how this would happen once institutions such as courts apply the theory (Diamantis, 2025, 8–19). Contexts admit competing characterizations, the values used to evaluate them have no ordering, and litigation turns both kinds of indeterminacy into an advantage for the party with more resources to frame a case (see also Rule, 2019). Over time, firms can change practices in steps small enough that none registers as a departure from expectations (Diamantis, 2025, 16–18).

The objection is strongest when applied to consent. In a novel or contested context, a court looking for the expectations the parties shared will often find only one written record of them, the privacy policy a user accepted (Diamantis, 2025, 15). Consent and norm-tracking then reinforce each other, because the agreement the user clicked through becomes evidence of the norm that legitimizes the practice.

For consent, each condition turns on a feature of the information flow that stays fixed when expectations change. Norms keep a descriptive role (they identify which information flows are expected in a context and supply the baseline against which departures appear), while the conditions supply the evaluation. Whether an information flow’s permissibility turns primarily on the subject’s authorization depends on whose claims the information flow engages, and the type of information and the parties’ relationship fix those claims however common the information flow becomes. Externalities do not shrink with habituation either. A person’s genome reveals facts about her relatives however accustomed people become to genetic testing. Whether a role-based duty applies depends on the dependence and information asymmetry in the relationship, and a patient depends on her physician’s discretion whether or not data sharing among clinics has become routine.

Foreseeability is most exposed to drift (the gradual shift in expectations as practices change in small steps), since a reasonable person standard can move with what people have grown used to. But the condition asks whether a subject can form an adequate representation of the downstream uses of her information, which depends on how opaque the information environment is (Sect. "Adequate Foreseeability"). A user accustomed to profiling knows that profiling happens, yet she still cannot foresee which inferences will be drawn from her data or to whom they will be sold.

Suppose an entrenched social norm holds that employers are entitled to access employees’ social media profiles as a condition of employment. Such a norm might be ‘contextually appropriate’ in the thin sense that it reflects actual expectations. But it fails the test because employees cannot foresee how their information will be used, combined, or retained (condition 4), and surveillance imposes externalities on co-workers and contacts whose information appears in those profiles (condition 3). Consent is therefore not the right principle, even though the norm treats it as sufficient.

Because the conditions do not track expectations, drift cannot by itself expand consent’s domain. A firm that changes a practice in small steps can make the practice expected. Habituation to each step leaves the practice’s externalities and the opacity of its downstream uses unchanged, so a practice that failed condition 3 or 4 at the start still fails it at the end. The privacy policy loses its evidentiary role as well. When condition 4 is not met, a clicked agreement cannot authorize the information flow, and because the test does not derive legitimacy from shared expectations, whatever the policy shows about the norm has no bearing on whether consent governs.

The test also narrows the two indeterminacies the objection identifies. Contextual integrity’s evaluative step draws on an open list of moral, political, and social values with no ordering among them (Diamantis, 2025, 9–10). For the question of whether consent is decisive, the test replaces that list with four conditions, each tied to a normative ground (consent’s normative power, the duties attached to roles, the agent relativity of authorization, and the epistemic requirements of authorization). Conditions 3 and 4 in particular admit degrees, so courts still have to judge how large an externality is or how much of an information flow’s downstream use a subject can foresee. Yet a judgement about who bears an information flow’s consequences is narrower than a judgement about how to weigh efficiency, democracy, and dignity against each other, and the parties can present evidence on it.

Context indeterminacy affects the test less because the conditions do not depend on which analogy a court adopts. The standard contextual-integrity treatment of web search compares it to a public library, where reading records are confidential, but Google can describe its users as consumers of a service or as products sold to advertisers, and each description captures part of the exchange (Diamantis, 2025, 12–13). The library analogy also supports conclusions that harm users. Libraries require patrons to identify themselves before borrowing, so a search engine that resembles a library could claim a right to demand identification before each search (Diamantis, 2025, 15–16). The test resolves the case without settling the analogy, because search histories used to build advertising profiles have downstream uses (inferences, auction bidding, sharing with advertisers) that no searcher can foresee. Condition 4 is therefore unmet under every available characterization, so institutional accountability governs the information flow. The identification norm does not carry over either, because a library requires identification to track the loans its institutional function depends on (Sect. "Subject-Centered Permissibility"), and a search involves no loan.

The test has the structure of one refinement the realist critique proposes, a set of fixed standards that limit how far changing norms can reduce privacy protection (Diamantis, 2025, 20–21). The critique doubts that a theory refined in this way would still be contextual integrity. The test avoids that difficulty because it operates on one parameter of the framework, the transmission principle, and leaves the characterization of contexts and the identification of their norms to contextual integrity. Part of the objection survives. When confidentiality or necessity governs in place of consent, applying those principles may require a court to characterize the context, and the indeterminacy the objection identifies applies there with full force. The other transmission principles need their own protection against drift.

The argument is consistent with Cohen’s account of privacy as constitutive of situated subjectivity, which holds that privacy protections must attend to structural conditions, not merely individual choices (Cohen, 2013, 1911–1918; Cohen, 2019, ch. 3). It also fits arguments that data governance should account for the relational and population-level dimensions of data production (Viljoen, 2021, 578–580). Like these accounts, the argument uses contextual norms as diagnostic tools (evidence about what information flows people expect and value), subject to independent normative scrutiny. AI data practices develop faster than stable contextual norms can form, so the conditions will often have to be applied where no settled norm yet exists, as Sect. "Implications for Regulation" does for AI training (Nissenbaum, 2019, 231–234).

# The test applied

## Seven illustrative cases

The following cases, organized by condition, apply the test to a range of information flows, from one in which consent is decisive (intimate recording) to one in which every condition is contestable (genetic testing).

The first is intimate recording, where consent is decisive. When two people decide whether to record an intimate encounter, permissibility depends on whether both authorize it. No role-based duty applies, externalities are minimal, and foreseeable uses are bounded. All four conditions are satisfied, so consent is the right principle (Slane & Langlois, 2018, 65–66). Non-consensual recording violates the subject’s authorizational standing. Even here, consent has limits, since later distribution to third parties is a separate information transfer, which can fall outside consent and into confidentiality (McGlynn & Rackley, 2017, 555–557).

Gender identity disclosure, the second case, illustrates subject-centered permissibility. Disclosure of gender identity without authorization is widely understood as a privacy violation. The type of information (identity-constitutive and consequential for safety, employment, and social standing) makes permissibility depend on the subject’s authorization. The other conditions also hold in a typical case, such as a person authorizing a friend to tell a colleague. No role-based duty applies to the friend’s disclosure, its consequences fall mainly on the subject, and she can foresee them because she knows the recipient and the setting.

The third is data breaches, where confidentiality has primacy. When a breach exposes records held by a custodian, the custodian had an independent duty to safeguard the information, arising from the custodial relationship, not from consent. Whether affected individuals ‘consented’ to data collection is irrelevant to the breach’s wrongfulness. Because confidentiality does not depend on the subject’s authorization, condition 2 is not met.

The fourth case, public health surveillance, generates collective benefits extending well beyond any single individual. Condition 3 is not met, so the governing principle (as existing public health law reflects) is necessity constrained by proportionality, not consent (Cofone, 2022, 635–637).

The fifth is social media platform data practices, where foreseeability is absent (and, as a separate question of genuine agreement, outside options are limited). A user accepting a platform’s terms of service cannot reasonably foresee the downstream uses, which include inferential profiling, cross-context tracking, real-time bidding in advertising auctions, sale to data brokers, and use in algorithmic decision-making affecting credit, employment, and insurance (Cofone, 2023, ch. 3; Information Commissioner’s Office, 2019, 4, 22–23; Federal Trade Commission, 2014, iv, vii). Agreement is present, but it cannot do the legitimating work of consent. The governing principle is institutional accountability, implemented through purpose limitation and transparency requirements, which does not depend on individual authorization. The EU Digital Services Act (Articles 26(3) and 28(2)), which prohibits platforms from targeting advertisements through profiling based on sensitive data or directed at users known with reasonable certainty to be minors, regardless of formally valid consent, is consistent with this logic. A ban is the limiting case of institutional accountability, in which the legislator decides in advance, through a second-order rule, that no justification by the controller is available. It reflects condition 4’s rationale because when foreseeability is structurally absent and the consequences extend to vulnerable populations, the law prohibits the information flow regardless of consent. The ban on profiling with sensitive data also reflects condition 3, because the DSA grounds it in harms, such as manipulation and discrimination, that reach groups (Recital 69). Consent still governs the information flows on the same platform that meet the four conditions, such as the delivery of a post or message to recipients the user selects.

In employment background checks, the sixth case, the conditions hold in degrees rather than failing outright. Subject-centered permissibility holds only in part. The information is about the applicant and its disclosure affects her prospects directly, but the employer’s interest in assessing fitness also bears on permissibility. The condition is satisfied for core disclosure (criminal record, professional credentials) but only partly satisfied for peripheral inquiries (social media history, credit scoring) whose connection to job fitness is weak.

Externalities are limited for each individual check but substantial in aggregate, particularly in labor markets. Criminal-record checks disproportionately exclude racial minorities (U.S. Equal Employment Opportunity Commission, 2012, § V.A.2; Pager, 2003, 955–959), credit checks correlate with socioeconomic status (Board of Governors of the Federal Reserve System, 2007), and cumulative screening can perpetuate patterns of exclusion that individual consent cannot address. Such effects are predictable population-level consequences of a practice governed by individual-level authorization.

Foreseeability is limited, because applicants may not know what databases will be consulted, what inferences will be drawn, or how information will interact with algorithmic scoring. Consent alone is insufficient. Governance combines role-constrained disclosure (limiting employer access to information bearing a demonstrable connection to the position), purpose limitation (restricting use to fitness assessment), and institutional accountability (audit and redress), supplemented by, but not reducible to, the applicant’s consent.

The last case, direct-to-consumer genetic testing, makes each condition contestable. When an individual submits a saliva sample to a company like 23andMe or AncestryDNA, the decision carries a strong subject-centered element, since it concerns the individual’s body, ancestry, and health risks. Condition 1 appears met. But genetic data is inherently relational. A person’s genome reveals probabilistic information about biological relatives (disease predispositions, carrier status, parentage) who have not consented (Humbert et al., 2013; Barocas & Levy, 2020, 605–607). Their claims also bear on whether the information transfer is permissible, so the individual’s authorization cannot settle it alone.

Whether condition 2 is met is contestable. Genetic testing companies are not physicians or lawyers, and the relationship is formally commercial, not clinical. But the sensitivity of the data, the information asymmetry, and the degree of trust users place in these services make a strong case that role-based duties of confidentiality attach. The company solicits intimate biological information under an implicit assurance that it will be used for specified purposes, creating obligations resembling those of a custodian, even without a formal professional relationship. If such duties are recognized, condition 2 is not met, and confidentiality limits legitimate uses regardless of the terms of service. If not, condition 2 is met, but the trust the company solicits and users rely on still gives a reason, short of a duty, to constrain secondary uses.

Condition 3 is not met, for a different reason from condition 1. Condition 1 concerns relatives’ claims over the information itself, whereas condition 3 concerns the burdens that downstream uses impose on relatives and on wider populations. Externalities are inherent in the information type. Genetic data necessarily discloses facts about biological relatives, and aggregate databases create population-level consequences, such as law enforcement access (Erlich et al., 2018, 690), research partnerships with pharmaceutical companies, and statistical patterns derived from one population applied to another. No individual consent transaction can address these, because they burden parties not present at the point of consent.

Condition 4 presents an asymmetry. Users can foresee the primary services (ancestry composition, health risk reports, relative matching) but not the downstream uses that have since emerged, which include the sale of aggregate data to pharmaceutical firms, law enforcement access through legal process or voluntary cooperation, research purposes unspecified at collection, and the database becoming a financial asset on corporate acquisition or insolvency. The 23andMe bankruptcy (In re 23andMe Holding Co., filed in 2025) illustrates the last, since users who consented to testing did not foresee their genomic data becoming a contestable asset in insolvency, subject to transfer to an acquirer whose identity and purposes were unknown at the time.

In genetic testing, the case for consent is strong, yet the conditions are unmet for structurally different reasons. The warranted governance is a layered regime. Consent governs the initial information transfer, authorizing the submission of a sample and the receipt of specified results. Confidentiality constrains secondary uses, confining data use to the purposes for which trust was solicited. Institutional accountability governs downstream processing, so research partnerships, law enforcement access, and database transfers require purpose limitation, oversight, and redress mechanisms independent of the original consent transaction. Condition 1’s partial satisfaction preserves consent for the core transaction, condition 2’s contestability motivates confidentiality constraints, condition 3’s failure requires governance addressing third-party effects, and condition 4’s failure requires institutional mechanisms substituting for foreseeability that individuals cannot achieve.

## A typology of transmission principles

When consent is not decisive, other principles take its place. The typology identifies seven principles that may govern information flows. The list comes from the condition failures the test identifies and from the governance mechanisms that legal, ethical, and institutional practice have developed in response. It is illustrative (i.e., additional principles may be warranted in contexts not addressed here). Each principle other than consent responds to a feature of the information flow (whose claims are at stake, what duties apply, who bears the consequences, or what the subject can foresee).

Consent is the right principle for localized, interpersonal, or tightly bounded information practices in which the subject’s authorization is the normatively central consideration.

Confidentiality governs information flows in which a custodian has acquired information in a relationship carrying an obligation of non-disclosure. Medical records, legal communications, and financial data held by advisors are standard examples (Richards & Hartzog, 2016, 459–460; Waldman, 2018, ch. 5–6). Confidentiality responds to failure of condition 2.

Under reciprocity, disclosure is justified because each party benefits from mutual exchange. Peer-to-peer sharing and certain research contexts are examples, since each participant typically benefits from the others’ disclosure and is burdened by their refusal (a partial failure of condition 3 in which the externalities fall on fellow participants).

Necessity governs information flows in which disclosure is required for the functioning of essential institutions or protection of vital interests, such as emergency medical treatment, law enforcement under due process, and public health surveillance during epidemics (Cofone, 2022, 635–637). Necessity, constrained by proportionality and purpose limitation, responds to failure of condition 3, when externalities are substantial and public goods are affected.

Role-constrained disclosure applies when parties occupy defined institutional roles that determine what information may legitimately move between them. Employer-employee, teacher-student, and government-citizen interactions are typically subject to role-based norms specifying the type and scope of legitimate information flows independent of individual consent. Role-constrained disclosure, like confidentiality, responds to failure of condition 2. The two differ in direction. Confidentiality limits onward flows of information a party already holds in a relationship of trust, whereas role-constrained disclosure limits what a party may request or receive.

Public interest justification governs information flows in which disclosure serves a recognized public interest, as in journalistic reporting, academic research, statistical analysis, and democratic accountability. Because permissibility then turns on the public interest rather than the subject’s standing, individual authorization cannot determine legitimacy, and the principle responds to failure of condition 1. The considerations that settle legitimacy are the weight of the public interest, proportionality, and safeguards. Institutional accountability often supplies those safeguards when public interest makes the information flow legitimate.

Institutional accountability subjects a controller to systemic regulatory oversight in place of individual consent. Purpose limitation, data minimization, audit requirements, and regulatory enforcement substitute for individual consent when consent cannot legitimize the information flow (Mulligan & Bamberger, 2018, 697; Rubinstein, 2011, 1409). It answers failures of condition 4, replacing individual authorization with systemic oversight when foreseeability cannot be achieved.

Often several conditions are unmet at once, and the resulting principles complement one another. A data practice may fail condition 2 (controller occupies a position of trust), condition 3 (processing generates population-level effects), and condition 4 (downstream uses are unforeseeable). The response is to layer the principles. Confidentiality constrains data acquired under trust, institutional accountability governs downstream processing beyond the custodial relationship, and necessity, constrained by proportionality, governs the information flows that produce population-level effects. The principles operate at different layers because the condition failures identify different normative concerns. Rather than defaulting to consent across all data practices, legislators can diagnose which conditions are absent and select the combination that responds to each unmet condition.

An alternative approach proposes ‘continuous control’ through recurring ‘data meeting points’ at which individuals review, adjust, and redirect the use of their data (Birnhack, 2026). Continuous control is compatible with the framework. When foreseeability is absent because of informational complexity that periodic review can address, rather than the structural opacity of algorithmic processing, continuous control may over time restore the conditions that bring an information flow within the domain of consent. Its reach is limited, though. When externalities are substantial (condition 3) or role-based duties apply (condition 2), continuous control does not make consent capable of legitimizing the information flow, however frequently exercised. Strategies that improve consent’s quality help only when the problem is poor execution (an enabling condition), not when consent is the wrong principle (a normative premise).

## Implications for regulation

The test has three uses for regulation. It explains why existing law already limits consent in some cases, it structures the balancing that existing law leaves open, and it identifies where reform should displace consent and which principle should replace it.

### Explaining existing law

When a legal regime already reflects the four conditions (as the GDPR partially does through its non-consent bases), the test explains why those bases are justified. The public interest basis, for example, answers a failure of condition 1, and the legal obligation basis, which rests on obligations that hold independently of the subject’s agreement, answers a failure of condition 2. The vital interests basis answers a failure of condition 3 with the necessity that such a failure calls for, since it permits processing necessary to protect the vital interests of the subject or of another person (Recital 46 GDPR pairs it with the public interest in its example of monitoring epidemics).

The test also explains provisions under which consent cannot legitimize an information flow. Article 10 of the GDPR reserves any comprehensive register of criminal convictions to official authority, so no agreement by the subjects can legitimize such a register in private hands. Such a register differs from an applicant’s disclosure of her own record to an employer, which Article 10 also restricts and which Sect. "Seven Illustrative Cases" treats as a layered regime. It fails conditions 1 and 3 because who may hold conviction records turns on public interests in criminal justice and rehabilitation, and the use of those records in hiring burdens groups beyond each subject.

### Structuring the legitimate interests balance

The test can structure the balancing that the GDPR’s legitimate interests basis under Article 6(1)(f) requires. Under that basis, the controller must show that its legitimate interests are not overridden by the data subject’s interests or fundamental rights and freedoms. The three-step test set out by the Court of Justice and the European Data Protection Board orders that inquiry (a legitimate interest, necessity, and balancing; Case C-252/21, 2023, para. 106; European Data Protection Board, 2026, para. 6), but its balancing factors do not identify which normative concern a given processing raises. The legitimate interests test has been criticized for indeterminacy, and EU supervisory authorities have adopted divergent approaches (Article 29 Working Party, 2014, 5; Lynskey, 2015, 186–192). The divergence has continued under the GDPR, as when the Dutch supervisory authority took the position that only interests ‘enshrined in and determined by law’ could be legitimate, a view the Court of Justice rejected (Case C-621/22, 2024, paras. 16, 39–40).

The four-condition test identifies the concern the controller must address. When foreseeability is absent (condition 4), the balance turns on whether the controller has implemented institutional accountability mechanisms (purpose limitation, audit trails, and impact assessments) that substitute for the epistemic function consent was supposed to serve. When externalities are substantial (condition 3), the balance turns on whether processing is necessary and proportionate to a legitimate aim, and whether the controller has addressed effects on parties beyond the data subject. The condition failure tells regulators what question to ask, so balancing becomes a structured inquiry into a specific concern.

### Reform

Reforms that displace consent where one of the conditions fails are not paternalistic because, when consent is the wrong transmission principle, displacing or complementing it does not override a genuine authorization. Critics of consent are often accused of paternalism, as though the only alternative to individual authorization is state-imposed restriction (see Solove, 2013, 1881–1882, 1894–1896). Confidentiality, necessity, and role-constrained disclosure are governance mechanisms matched to features of the information flows they address, such as the duties a relationship carries or who bears an information flow’s consequences. A confidentiality obligation on a platform’s use of data solicited under conditions of trust fits relationships where sensitive information is entrusted for a specified purpose. The typology shifts the question from *whether* to limit consent’s role to *which* principle fits the context. That question turns on whose claims the information flow engages, what duties apply, who bears its consequences, and what the subject can foresee, and parties can argue about each of these on evidence. Regulators defending non-consent governance therefore need not justify it as an interference with individual choice. They must instead show that the selected principle fits the information flow, as necessity does when externalities are substantial and institutional accountability does when foreseeability is structurally absent.

In regimes centered on consent, the test calls for ending consent’s status as the default legal basis. Statutes such as PIPEDA make consent the rule and every other basis an enumerated exception, so an organization must obtain consent for any information flow that is not explicitly covered by an exception, including flows that fail one or more of the four conditions. That design places the burden of justification on the other principles, which must each be carved out, while consent’s application to an information flow is presumed. A reformed statute would set out several legal bases, each tied to the condition whose failure it answers (public interest for condition 1, role-based duties for condition 2, necessity and proportionality for condition 3, and institutional accountability for condition 4), and would reserve consent for information flows that meet all four. Canada’s Bill C-36, tabled in June 2026 to replace PIPEDA, for example, adds exceptions to consent but keeps consent as the rule from which those exceptions depart (Bill C-36, 2026). Its exceptions are justified to the extent that they track condition failures, but the bill still leaves consent to govern every information flow its drafters did not anticipate.

Consent fatigue (a form of decision fatigue described in Sect. "Three Dimensions of Autonomy") results from the sheer number of consent requests and lowers the quality of decisions consent is supposed to embody (Schermer et al., 2014). The standard response is to improve consent interfaces through shorter notices, layered disclosure, and friction. Such fixes presuppose that the problem is implementation. But if many information flows currently subject to consent requirements should be governed by other principles, the volume of consent requests is itself the problem. Narrowing consent’s domain to information flows that meet all four conditions reduces the decisions demanded of individuals and reserves consent for cases in which it carries autonomy value. A regulatory environment structured by the typology would not ask users to consent to inferential profiling or cross-context tracking, because those practices do not meet conditions 3 and 4 and would be governed by institutional accountability. It would ask users to consent to the recording of an intimate encounter or disclosure of identity-constitutive information, because those satisfy the conditions and consent is decisive. The result would be fewer but more meaningful consent decisions, which would strengthen authorizational autonomy.

The test also lets regulators evaluate novel data practices for which stable contextual norms have not emerged, which contextual integrity has difficulty doing. Inferential profiling, AI training on personal data, and cross-context behavioral tracking develop faster than settled expectations. Contextual integrity’s descriptive apparatus identifies departures from existing norms, but when norms are unsettled, departure-based analysis is less useful. A regulator can put the four conditions to the practice itself without waiting for expectations to consolidate. Conditions 3 and 4 are not met for training general-purpose AI models on personal data. Externalities extend to the population affected by the model’s outputs, including individuals whose data was never collected (Barocas & Nissenbaum, 2014, 61–63; Barocas & Levy, 2020, 564), and downstream uses are unforeseeable because the model’s applications are open-ended and determined by the providers and deployers of the systems that integrate it rather than by the controller that collected the training data (AI Act, art 3(63); Bommasani et al., 2021, 9). Institutional accountability, implemented through purpose limitation, therefore governs. The controller must show that processing is confined to stated purposes, that third-party effects have been assessed, and that audit and redress mechanisms are in place.

The test can also guide legislative drafting. In health data regulation, for example, condition 2 fails for the physician–patient relationship, condition 3 for public health uses, and condition 4 for secondary research. A statute drafted on this basis would impose fiduciary obligations on clinical custodians, necessity and proportionality requirements on public health processing, and institutional accountability with ethics review on secondary research, rather than a single consent mechanism with sectoral carve-outs. The same diagnostic applies to financial data, educational records, and platform data, each with its own configuration of condition failures and so its own combination of principles. While the mapping helps in selecting a transmission principle and the safeguards it calls for, which institutions apply them, and with what enforcement powers, depends on the legal system.

Legislators can apply the test from either of two starting points. A legislator who begins by identifying the harms a data practice produces and asks what regulation is needed can arrive at the same allocation of principles as one who begins by asking whether consent can govern the practice, since the condition failures identify both why consent is inappropriate and what governance is warranted. Legislation focused on the harms it addresses defines the space within which consent then operates, and the four conditions draw that boundary. The two starting points converge to the extent that the harms a practice produces are the effects the conditions track (burdens on third parties, uses the subject cannot foresee, and breaches of role-based trust).

## Conclusion

A mistake common to privacy and data protection in most jurisdictions is to treat consent as a universal transmission principle, although it is suited to a bounded class of information flows. The test developed in this paper identifies that class as information flows whose permissibility turns primarily on the subject’s authorization, that are not already subject to role-based duties, that impose limited burdens on third parties, and whose downstream consequences are foreseeable. Outside this domain, consent cannot by itself legitimize information flows, and other principles (such as confidentiality, necessity, and institutional accountability) should govern them.

The account leaves some questions open. Some of the conditions admit degrees, so courts must still judge whether a partly satisfied condition should count as met in some cases, the other transmission principles need protection against drift, and which institutions apply the selected principles depends on the legal system. Because applications are context-sensitive, the examples that illustrate the test do not form a comparative survey.

Individual consent remains important. It is often warranted, and it is crucial when the conditions for authorization are satisfied. Data governance that reserves consent for this domain and assigns other principles otherwise protects authorizational and structural autonomy more effectively than data governance that demands authorization across all information flows and secures meaningful authorization in few of them.

**Author contributions** This manuscript has only one author.

**Data availability** No datasets were generated or analysed during the current study.

## Declarations

**Competing interests** The authors declare no competing interests.